\pdfoutput=1
\documentclass[journal]{IEEEtran}

\usepackage{amsmath, amssymb, amsthm}
\usepackage{booktabs}
\usepackage{array}
\usepackage{graphicx}
\usepackage{cite}
\usepackage{hyperref}
\hypersetup{hidelinks}

\newtheorem{theorem}{Theorem}
\newtheorem{lemma}[theorem]{Lemma}
\newtheorem{proposition}[theorem]{Proposition}

\theoremstyle{definition}
\newtheorem{definition}[theorem]{Definition}
\newtheorem{remark}[theorem]{Remark}

\begin{document}

\title{Algebraic Symmetry and Limited Independence for \texorpdfstring{$\Theta(n)$}{Theta(n)}-Multiplicative Improvements to the Linear Gilbert--Varshamov Bound}

\author{Yuan Zhu\\
\texttt{41656955@qq.com}}

\maketitle

\begin{abstract}
The Gilbert--Varshamov (GV) bound is a foundational benchmark in coding theory. Recent work achieved a $\Theta(n)$-multiplicative improvement for $q$-ary linear codes of length $n$ and arbitrary rate via uniformly random generator matrices and projective independence. This paper studies how two structured mechanisms---algebraic symmetry and limited independence---achieve linear-order improvements without full matrix randomness. First, for every prime power $q\ge 4$ and admissible rational rate with denominator $r\ge 2$ dividing $n$, we construct a constacyclic single-multiplier ensemble over an irreducible binomial extension of $\mathbb{F}_q$. Weight-preserving multiplicative orbits of size $(q-1)n/r$ yield a $\Theta(n)$ improvement using only one uniformly random nonzero extension-field element ($n\log_2 q+o(1)$ bits of entropy), with projective constant $1/r$ (including rate $1/2$ for every odd $q\ge 5$); we also prove a binary-field obstruction to this mechanism. Second, for every prime power $q$ and fixed relative distance in $(0, 1-1/q)$, we construct systematic linear codes of length $n$ and dimension $k$ achieving a $\Theta(n)$ improvement for all sufficiently large $n$ whenever $k$ satisfies an explicit GV-type condition. Using $t$-term linearized polynomials to provide exact $t$-wise independence via Moore's determinant (for an explicit order $t=\Theta(n)$ with $t\le k+1$), together with full-space pooling, projective circuit counting, and hyperplane elimination, we show that $t < n-k-1$ holds automatically for large $n$. Thus linearized polynomials always suffice, with randomness entropy $t\max\{k+1,n-k-1\}\log_2 q$ bits, which is optimal among uniform $t$-wise independent linear ensembles.
\end{abstract}


\section{Introduction}

\IEEEPARstart{L}{et} $q$ be a prime power and let $\mathbb{F}_q$ denote the finite field of order $q$. For positive integers $n$ and $d$, let $A_q(n,d)$ denote the maximum cardinality of a $q$-ary code of length $n$ and minimum Hamming distance at least $d$, and let
\begin{equation}
V_q(n, d-1) = \sum_{i=0}^{d-1} \binom{n}{i} (q-1)^i
\end{equation}
denote the volume of the $q$-ary Hamming ball $B_q(n, d-1) = \{x \in \mathbb{F}_q^n : \mathrm{wt}(x) \le d-1\}$. The classical Gilbert--Varshamov (GV) bound \cite{Gilbert1952, Varshamov1957} asserts that
\begin{equation}
A_q(n,d) \ge \frac{q^n}{V_q(n,d-1)},
\end{equation}
and Varshamov's argument guarantees that the same asymptotic trade-off is achieved by linear $[n,k,d]_q$ codes whenever $q^k - 1 < (q-1) q^n / V_q(n, d-1)$. Although algebraic-geometric codes of Tsfasman, Vl\u{a}du\c{t}, and Zink \cite{TVZ1982} surpass the asymptotic GV bound for linear codes over square alphabets $q \ge 49$ (and nonlinear refinements reach slightly smaller large alphabets), the GV bound remains the best known asymptotic lower bound over small alphabets, particularly for $q=2$.

Consequently, finite-length multiplicative improvements to the GV bound have attracted sustained attention.

For \emph{linear} codes, however, graph-theoretic independent sets do not preserve linearity, making linear-order improvements significantly more challenging. Two major milestones define the state of the art for linear codes:
\begin{enumerate}
    \item \textbf{Gaborit--Z\'emor Double-Circulant Codes \cite{GaboritZemor2008}:} Gaborit and Z\'emor constructed binary random double-circulant codes $C_a=\{(x(Z),a(Z)x(Z)):x(Z)\in R\}$ over $R=\mathbb{F}_2[Z]/(Z^n+1)$, with block length $N=2n$ and rate $1/2$. The ensemble uses $n=N/2$ random bits and is invariant under simultaneous cyclic shifts of the two coordinate blocks. Full-length orbits provide the main $1/n$ gain, while shorter orbits contribute additional \emph{parasite terms} that must be controlled through cyclic-code weight distributions. Their infinite prime-power-length theorem gives a threshold $V_2(2n,w)\leq b n2^n$ for admissible primes $p$ and lengths $n=p^m$. Although Theorem~8 states $b<0.23$, its displayed numerical estimates also permit the endpoint $b=0.23$: with $c_2=4.3$ and $p\geq14^3$, the probability bound is at most $0.23\cdot4.3+8.6/14^3<0.993<1$. Thus $b=0.23$ is a valid sufficient choice, corresponding to $c=b/2=0.115$ in the projective normalization used below. A separate prime-length estimate gives the better value $c=1/4$ when $2$ is primitive modulo the prime length \cite{Kasami1974,GaboritZemor2008}, but this special case should not be conflated with the stated prime-power-length bound. The construction remains restricted to the binary alphabet, rate $1/2$, and selected block lengths.
    \item \textbf{Yuan--Zhu Random Generator Matrix $G$ \cite{YuanZhu2026b}:} For general $q$-ary linear codes of arbitrary rate, Hao, Huang, Livshyts, and Tikhomirov \cite{Hao2022} and Yuan and Zhu \cite{YuanZhu2026a} previously achieved $\Theta(\sqrt{n})$-multiplicative improvements. Recently, Yuan and Zhu \cite{YuanZhu2026b} resolved the open problem of attaining a $\Theta(n)$-multiplicative improvement for every prime power $q$, every fixed $0 < \delta < 1 - 1/q$, and arbitrary rate. Their key paradigm shift is to sample a uniformly random $(k+1) \times n$ generator matrix $G \in \mathbb{F}_q^{(k+1)\times n}$, allow $O(n)$ low-weight projective points in $S(G)$, prove via an exponential sum-of-balls bound \cite{YuanZhu2026a} and a union bound over minimally projectively dependent sets that $S(G)$ is projectively independent with high probability, and finally eliminate all low-weight points simultaneously by restricting to the kernel of a single linear functional at the cost of one dimension.
\end{enumerate}
Concurrently, Sa\u{g}lam \cite{Saglam2026} obtained an $\Omega(n)$-multiplicative improvement for binary linear codes across a broad distance regime via uniformly random parity-check matrices and odd-circuit avoidance, likewise relying on $\Theta(n^2)$ random bits.

\subsection{Contributions and Organization}

These results illustrate a trade-off between algebraic symmetry and generality. The Gaborit--Z\'emor double-circulant ensemble uses only $N/2$ random bits, but is restricted to binary rate-$1/2$ codes and selected lengths; its prime-power-length construction admits the explicit sufficient projective constant $0.115$ in the normalization used here, while a separate prime-length case gives $1/4$ under an additional primitive-root hypothesis. The constacyclic construction below also uses a single extension-field multiplier and has linear randomness entropy, and it attains constant $1/2$ at rate $1/2$ for every odd prime power $q\geq5$ along admissible lengths. The Yuan--Zhu construction applies to all prime powers, all sufficiently large lengths, and all rates covered by its theorem, but samples a full $(k+1)\times N$ matrix and therefore uses $(k+1)N\log_2q=\Theta(N^2\log q)$ bits of entropy. Table~\ref{tab:comparison} summarizes the parameters and trade-offs of these four constructions.

\begin{table*}[t]
\centering
\caption{Comparison of Linear-Code Constructions Achieving a $\Theta(N)$-Multiplicative GV Improvement}
\label{tab:comparison}
\footnotesize
\setlength{\tabcolsep}{4pt}
\begin{tabular*}{\textwidth}{@{\extracolsep{\fill}}p{2.9cm}p{3.2cm}p{1.9cm}p{3.4cm}p{2.9cm}p{2.3cm}@{}}
\toprule
\textbf{Scheme} & \textbf{Alphabet and rate} & \textbf{Block length} & \textbf{Randomness entropy bits} & \textbf{Parasite terms} & \textbf{Constant $c$} \\
\midrule
Gaborit--Z\'emor \cite{GaboritZemor2008} & $q=2$, $R=1/2$ & $N=2p^j$ & $N/2$ & Yes (short cyclic orbits) & $0.115$ \\
Constacyclic $\alpha x$ & $q\geq4$, $R=k'/r$ & $N=m_{\mathrm{cyc}}r$ & $\log_2(q^N-1)$ & None (field) & $1/r$ \\
Yuan--Zhu $G$ \cite{YuanZhu2026b} & All $q$, every admissible rate & All large $N$ & $(k+1)N\log_2q$ & None & $\gamma/[4q(q-1)]$ \\
Systematic linearized map $L(x)$ & All $q$, every admissible rate & All large $N$ & $Mt\log_2q$ & None & $\gamma/[4q(q-1)]$ \\
\bottomrule
\end{tabular*}
\vspace{4pt}
\par\noindent\raggedright\footnotesize
\textit{Note:} All constants $c$ are sufficient constants under the unified projective normalization $\frac{q^k-1}{q-1}<cN\frac{q^N}{V_q(N,d-1)}$ (for finite lengths, the exact inequalities in the corresponding theorems apply). For the constacyclic scheme, $m_{\mathrm{cyc}}=N/r$. For the systematic scheme, $M=\max\{k+1,N-k-1\}$ and $t=\min\{k+1,\lfloor\gamma N/(q-1)\rfloor\}$, where $\gamma=\gamma(q,\delta)$ is from Lemma~\ref{lem:sum-decay}.
\end{table*}

In this paper, we study two algebraic constructions over finite field extensions and compare them with the existing random-matrix and double-circulant approaches:
\begin{itemize}
    \item In Section~\ref{sec:prelim}, we establish notation and recall the probabilistic and algebraic lemmas used later.
    \item In Section~\ref{sec:baseline}, we present the baseline single-multiplier ensemble $C_\alpha=\alpha V\subseteq\mathbb{F}_{q^n}$, prove the classical linear GV bound using one uniformly random nonzero extension-field element, and explain why its one-dimensional random seed does not provide the higher-order independence used in the projective-circuit argument.
    \item In Section~\ref{sec:constacyclic}, we prove a binary obstruction to nontrivial weight-preserving field multiplication and introduce a constacyclic $\alpha x$ construction for all $q\geq4$. The construction uses irreducible binomial extensions, has no cyclic-ideal parasite terms, and achieves constant $c=1/r$ for the admissible rates $k'/r$.
    \item In Section~\ref{sec:linearized}, we give a systematic construction using $t$-wise independent linear maps. The ensemble is described for all parameter regimes, including the saturated case in which the full space of linear maps is necessary. Under the main theorem's hypotheses, we prove that $t\leq\min\{k+1,N-k-1\}$ for sufficiently large $N$, so the theorem is realized entirely by linearized polynomials. We prove the $\Theta(N)$ improvement and determine the minimum randomness among uniform linear ensembles with this independence property.
    \item In Section~\ref{sec:conclusion}, we summarize the four constructions and discuss open problems.
\end{itemize}

\section{Preliminaries}
\label{sec:prelim}

Throughout the paper, $q$ is a prime power and $\mathbb{F}_q^* = \mathbb{F}_q \setminus \{0\}$. For a finite nonempty set $S$, $\mathrm{Unif}(S)$ denotes the uniform distribution on $S$. The $q$-ary entropy function is defined for $x \in (0, 1 - 1/q)$ by
\begin{equation}
H_q(x) = x\log_q(q-1) - x\log_q x - (1-x)\log_q(1-x),
\end{equation}
which is strictly increasing on $(0, 1 - 1/q)$. For $d - 1 = \lfloor \delta n \rfloor$ with fixed $0 < \delta < 1 - 1/q$, it is standard that $q^{H_q(\delta)n - o(n)} \le V_q(n, d-1) \le q^{H_q(\delta)n}$.

For an integer $k \ge 1$, the $k$-dimensional projective space over $\mathbb{F}_q$ is $\mathbb{P}^k(\mathbb{F}_q) = (\mathbb{F}_q^{k+1} \setminus \{0\}) / \mathbb{F}_q^*$, whose elements are equivalence classes $[x] = \{\lambda x : \lambda \in \mathbb{F}_q^*\}$ and whose cardinality is $|\mathbb{P}^k(\mathbb{F}_q)| = (q^{k+1}-1)/(q-1)$.

\begin{definition}[Projective Independence \cite{YuanZhu2026b}]
A subset $T = \{[x_1], \dots, [x_t]\} \subseteq \mathbb{P}^k(\mathbb{F}_q)$ is \emph{projectively independent} if the representatives $x_1, \dots, x_t$ are $\mathbb{F}_q$-linearly independent in $\mathbb{F}_q^{k+1}$; otherwise $T$ is \emph{projectively dependent}. A projectively dependent set is \emph{minimally projectively dependent} if every proper subset of it is projectively independent.
\end{definition}

Clearly, projective independence is independent of the choice of representatives. Moreover, any projectively dependent set contains a minimally projectively dependent subset $\{[x_1], \dots, [x_r], [y]\}$ with $2 \le r \le k+1$, where $x_1, \dots, x_r$ are linearly independent and $y = \sum_{i=1}^r \lambda_i x_i$ for unique nonzero scalars $\lambda_1, \dots, \lambda_r \in \mathbb{F}_q^*$ (up to a common scalar).

We recall two key ingredients from Yuan and Zhu \cite{YuanZhu2026a, YuanZhu2026b}.

\begin{lemma}[Exponential Decay of Sums of Low-Weight Vectors \cite{YuanZhu2026a, YuanZhu2026b}]
\label{lem:sum-decay}
Fix a prime power $q$ and a constant $0 < \delta < 1 - 1/q$, and let $d - 1 = \lfloor \delta n \rfloor$. There exists a constant $\gamma = \gamma(q, \delta) > 0$ such that for all sufficiently large $n$ and every integer $2 \le r \le n$, if $u_1, \dots, u_r \stackrel{\text{i.i.d.}}{\sim} \mathrm{Unif}(B_q(n, d-1))$, then
\begin{equation}
\Pr\left[u_1 + \dots + u_r \in B_q(n, d-1)\right] \le e^{-\gamma n}.
\end{equation}
\end{lemma}

\begin{lemma}[Hyperplane Elimination \cite{YuanZhu2026b}]
\label{lem:hyperplane}
Let $V$ be a $(k+1)$-dimensional vector space over $\mathbb{F}_q$, and let $S \subseteq \mathbb{P}(V)$ be a projectively independent set of projective points. Then there exists a $k$-dimensional subspace $V' \subseteq V$ such that $\mathbb{P}(V') \cap S = \emptyset$.
\end{lemma}

\begin{IEEEproof}
If $S = \emptyset$, any $k$-dimensional subspace $V' \subseteq V$ suffices. Otherwise, let $S = \{[s_1], \dots, [s_t]\}$. Since $S$ is projectively independent, $s_1, \dots, s_t$ are linearly independent with $1 \le t \le k+1$. Extend $\{s_1, \dots, s_t\}$ to a basis $\{s_1, \dots, s_{k+1}\}$ of $V$, and define a nonzero $\mathbb{F}_q$-linear functional $\varphi : V \to \mathbb{F}_q$ by $\varphi(s_i) = 1$ for $1 \le i \le t$ and $\varphi(s_i) = 0$ for $t+1 \le i \le k+1$. Set $V' = \ker(\varphi)$. Then $\dim_{\mathbb{F}_q} V' = k$. For any $[s_i] \in S$ and any $\lambda \in \mathbb{F}_q^*$, $\varphi(\lambda s_i) = \lambda \ne 0$, so $s_i \notin V'$. Thus $\mathbb{P}(V') \cap S = \emptyset$.
\end{IEEEproof}

\section{The Baseline Single-Multiplier \texorpdfstring{$\alpha x$}{alpha x} Scheme}
\label{sec:baseline}

A remarkably simple algebraic proof of the classical GV bound views message vectors as elements of the finite field extension $\mathbb{F}_{q^n}$ and encodes them via multiplication by a single random nonzero field element $\alpha \in \mathbb{F}_{q^n}^*$.

Fix any $\mathbb{F}_q$-basis of $\mathbb{F}_{q^n}$, which identifies $\mathbb{F}_{q^n} \cong \mathbb{F}_q^n$ as an $\mathbb{F}_q$-vector space and induces the Hamming weight $\mathrm{wt}(\cdot)$ on $\mathbb{F}_{q^n}$. Let $V \subseteq \mathbb{F}_{q^n}$ be an arbitrary fixed $k$-dimensional $\mathbb{F}_q$-linear subspace ($1 \le k < n$). For each $\alpha \in \mathbb{F}_{q^n}^*$, define the $q$-ary linear code
\begin{equation}
C_\alpha = \alpha V = \{\alpha x : x \in V\} \subseteq \mathbb{F}_{q^n}.
\end{equation}
Since $\alpha \ne 0$ and $\mathbb{F}_{q^n}$ is a field, multiplication by $\alpha$ is an $\mathbb{F}_q$-linear bijection, so $\dim_{\mathbb{F}_q}(C_\alpha) = k$ deterministically.

\begin{theorem}[Classical GV Bound via Single Multiplier]
\label{thm:baseline-gv}
Let $q$ be a prime power and let $1 \le k < n$, $2 \le d \le n$. If
\begin{equation}
\frac{q^k - 1}{q - 1} < \frac{q^n - 1}{V_q(n, d-1) - 1},
\end{equation}
then for any fixed $k$-dimensional $\mathbb{F}_q$-subspace $V \subseteq \mathbb{F}_{q^n}$, there exists $\alpha \in \mathbb{F}_{q^n}^*$ such that $C_\alpha = \alpha V$ is an $[n, k, d]_q$ linear code.
\end{theorem}

\begin{IEEEproof}
Let $B^* = B_q(n, d-1) \setminus \{0\}$, so $|B^*| = V_q(n, d-1) - 1$. Draw $\alpha \sim \mathrm{Unif}(\mathbb{F}_{q^n}^*)$ and let $X(\alpha) = |\{\,[x] \in \mathbb{P}(V) : \alpha x \in B^*\,\}|$ denote the number of low-weight projective points in $C_\alpha$. For every fixed $[x] \in \mathbb{P}(V)$, since $x \ne 0$, the map $\alpha \mapsto \alpha x$ is a bijection from $\mathbb{F}_{q^n}^*$ onto $\mathbb{F}_{q^n}^*$. Therefore,
\begin{equation}
\Pr_{\alpha}[\alpha x \in B^*] = \frac{|B^*|}{q^n - 1} = \frac{V_q(n, d-1) - 1}{q^n - 1}.
\end{equation}
By linearity of expectation over all $|\mathbb{P}(V)| = (q^k - 1)/(q - 1)$ projective points in $\mathbb{P}(V)$,
\begin{equation}
\mathbb{E}_{\alpha}[X(\alpha)] = \frac{q^k - 1}{q - 1} \cdot \frac{V_q(n, d-1) - 1}{q^n - 1} < 1.
\end{equation}
Since $X(\alpha)$ takes non-negative integer values, there exists $\alpha \in \mathbb{F}_{q^n}^*$ with $X(\alpha) = 0$. For this $\alpha$, $C_\alpha \cap B^* = \emptyset$, so $d(C_\alpha) \ge d$.
\end{IEEEproof}

\begin{remark}[Limitations of the Baseline $\alpha x$ Scheme]
Theorem~\ref{thm:baseline-gv} uses a single uniformly random element of $\mathbb{F}_{q^n}^*$, whose entropy is $\log_2(q^n-1)=n\log_2q+o(1)$ bits, because linearity of expectation requires merely one-wise uniformity. For $q=2$, a further $3/2$ improvement in the projective constant follows by starting with a $(k+1)$-dimensional subspace: if
\[
\frac{(2^{k+1}-1)(V_2(n,d-1)-1)}{2^n-1}<3,
\]
then some multiplier has at most two low-weight projective points. Any two distinct projective points are linearly independent, so Lemma~\ref{lem:hyperplane} eliminates them while reducing the dimension by one.

The same single-multiplier ensemble does not provide the multi-wise uniformity needed for the later circuit-counting argument. Indeed, for fixed nonzero $x_1$, observing $\alpha x_1$ determines $\alpha$ and therefore determines every other output $\alpha x_2$. Moreover, a nonempty event in the sample space $\mathbb{F}_{q^n}^*$ has probability at least $1/(q^n-1)$, so this ensemble cannot support a direct union-bound estimate at the $q^{-\Theta(n^2)}$ scale that arises from $\Theta(n)$ independent constraints.
\end{remark}

\section{The Constacyclic \texorpdfstring{$\alpha x$}{alpha x} Scheme for \texorpdfstring{$q\geq4$}{q >= 4}}
\label{sec:constacyclic}

Instead of breaking the multiplicative correlation of $\alpha x$, one can harness it by choosing a basis and subspace $V$ that admit a large \emph{weight-preserving} multiplicative symmetry group, forcing low-weight codewords to cluster into orbits of size $\Theta(n)$. Before presenting the construction, we establish why this mechanism is algebraically impossible over $\mathbb{F}_{2^n}$.

\subsection{Binary-Field Obstruction to the Multiplicative Symmetry}

\begin{proposition}[No Weight-Preserving Field Multiplication over Binary Extensions]
\label{prop:q2-obstruction}
With respect to any $\mathbb{F}_2$-basis of $\mathbb{F}_{2^n}$, there is no element $g \in \mathbb{F}_{2^n} \setminus \{1\}$ such that the multiplication map $x \mapsto gx$ preserves the Hamming weight on $\mathbb{F}_{2^n}$.
\end{proposition}

\begin{IEEEproof}
Over $\mathbb{F}_2$, the only $\mathbb{F}_2$-linear maps on $\mathbb{F}_2^n$ that preserve Hamming weight are coordinate permutations (since $\mathbb{F}_2^* = \{1\}$). Every coordinate permutation fixes the all-ones vector $\mathbf{1} = \sum_{i=1}^n e_i \ne 0$. If $x \mapsto gx$ preserves Hamming weight, then $g \cdot \mathbf{1} = \mathbf{1}$, so $(g - 1)\mathbf{1} = 0$. Because $\mathbb{F}_{2^n}$ is a field and $\mathbf{1} \ne 0$, it follows that $g = 1$.
\end{IEEEproof}

Proposition~\ref{prop:q2-obstruction} rules out a direct binary analogue of this particular weight-preserving field-multiplication mechanism; it does not rule out all field-based constructions. Gaborit and Z\'emor \cite{GaboritZemor2008} instead use the reducible cyclic ring $\mathbb{F}_2[Z]/(Z^n+1)$ and a double-circulant code construction, where short cyclic orbits (the parasite terms) require separate control.

\subsection{An Explicit Constacyclic Construction for \texorpdfstring{$q \ge 4$}{q >= 4}}

Multiplication by $g=Z^r$ in the power basis is a monomial transformation: it cyclically shifts coordinates within the $r$ residue classes and multiplies wrapped coordinates by $\lambda$, so it preserves Hamming weight. The restriction $q\geq4$ below is used to obtain infinite families of irreducible binomial degrees, not merely to obtain a nontrivial scalar in $\mathbb{F}_q^*$. We use Capelli's irreducibility criterion \cite{LidlNiederreiter}.

\begin{lemma}[Irreducible Binomials over $\mathbb{F}_q$ \cite{LidlNiederreiter}]
\label{lem:capelli}
Let $q$ be a prime power, $\lambda \in \mathbb{F}_q^*$, and $n \ge 1$ an integer. The binomial $Z^n - \lambda$ is irreducible over $\mathbb{F}_q$ if and only if: (i) every prime divisor of $n$ divides $\mathrm{ord}(\lambda)$ and does not divide $(q-1)/\mathrm{ord}(\lambda)$; and (ii) if $4 \mid n$, then $4 \mid (q-1)$.
\end{lemma}

The Capelli criterion also gives explicit infinite families of admissible degrees. Choose a primitive element $\lambda\in\mathbb{F}_q^*$. If $q$ is even, choose any prime $\ell\mid(q-1)$; if $q\equiv3\pmod4$, choose any odd prime $\ell\mid(q-1)$; and if $q\equiv1\pmod4$, take $\ell=2$. In each case, $Z^{\ell^s}-\lambda$ is irreducible for every $s\geq1$. In addition, for every odd prime power $q\geq5$, one can choose even degrees: take $n=2^s$ when $q\equiv1\pmod4$, and take $n=2\ell^s$ when $q\equiv3\pmod4$, with any odd prime $\ell\mid(q-1)$. The irreducibility in these even-degree cases follows directly from the same criterion; in particular, it provides an admissible sequence with $r=2$ and rate $1/2$.

\begin{theorem}[Constacyclic \texorpdfstring{$\Theta(n)$}{Theta(n)}-Improvement]
\label{thm:constacyclic}
Let $q \ge 4$ be a prime power, let $m_{\mathrm{cyc}}\geq1$ and $r\geq2$ be integers, and set $n=m_{\mathrm{cyc}}r$. Suppose that $Z^n-\lambda$ is irreducible over $\mathbb{F}_q$ for some $\lambda\in\mathbb{F}_q^*$. For any integer $1\leq k'\leq r-1$, set $k=k'm_{\mathrm{cyc}}$, and let $2\leq d\leq n$. If
\begin{equation}
\label{eq:constacyclic-bound}
\frac{q^k - 1}{q - 1} < \frac{n}{r} \cdot \frac{q^n - 1}{V_q(n, d-1) - 1},
\end{equation}
then there exists an $[n, k, d]_q$ linear code of rate $R = k'/r$.
\end{theorem}

\begin{IEEEproof}
Let
\[
K=\mathbb{F}_q[Z]/(Z^n-\lambda)\cong\mathbb{F}_{q^n}
\]
with the power basis $1,Z,\ldots,Z^{n-1}$, and put $g=Z^r$. Then $g^{m_{\mathrm{cyc}}}=\lambda$. The elements
\[
\{1,g,\ldots,g^{m_{\mathrm{cyc}}-1}\}=\{1,Z^r,\ldots,Z^{(m_{\mathrm{cyc}}-1)r}\}
\]
are distinct members of the power basis and hence are linearly independent over $\mathbb{F}_q$. It follows that the subfield $E=\mathbb{F}_q(g)$ has degree exactly $m_{\mathrm{cyc}}$ over $\mathbb{F}_q$, and
\[
E=\operatorname{span}_{\mathbb{F}_q}\{1,g,\ldots,g^{m_{\mathrm{cyc}}-1}\}\cong\mathbb{F}_{q^{m_{\mathrm{cyc}}}}.
\]
Choose a $k'$-dimensional $E$-linear subspace $V\subseteq K$, for example
\[
V=\bigoplus_{i=0}^{k'-1}EZ^i.
\]
The direct sum holds because the exponents $rj+i$ ($0\leq j<m_{\mathrm{cyc}}$, $0\leq i<k'$) are distinct and lie in $\{0,\ldots,n-1\}$; consequently $\dim_{\mathbb{F}_q}V=k'm_{\mathrm{cyc}}=k$.

Draw $\alpha$ uniformly from $K^*$ and set $C_\alpha=\alpha V$. Let
\[
X(\alpha)=\bigl|C_\alpha\cap(B_q(n,d-1)\setminus\{0\})\bigr|.
\]
For every fixed nonzero $v\in K$, exactly $q^k-1$ choices of $\alpha\in K^*$ satisfy $v\in\alpha V$. Therefore
\[
\mathbb{E}X(\alpha)=\bigl(V_q(n,d-1)-1\bigr)\frac{q^k-1}{q^n-1}.
\]
Multiplication by $g=Z^r$ shifts the power-basis coordinates by $r$ positions and multiplies the wrapped coordinates by $\lambda$; it therefore preserves Hamming weight. Since $gV=V$, every code $C_\alpha$ is invariant under multiplication by $g$. Thus, for any nonzero $c\in C_\alpha$, all vectors
\[
\{\mu g^j c:\mu\in\mathbb{F}_q^*,\ 0\leq j<m_{\mathrm{cyc}}\}
\]
lie in $C_\alpha$ and have the same weight. They are pairwise distinct: an equality with two different exponents would imply $g^h\in\mathbb{F}_q^*$ for some $1\leq h<m_{\mathrm{cyc}}$, contradicting the linear independence of $1,g,\ldots,g^{m_{\mathrm{cyc}}-1}$. Hence $X(\alpha)>0$ implies $X(\alpha)\geq(q-1)m_{\mathrm{cyc}}$. Markov's inequality now gives
\begin{align}
\Pr_\alpha[d(C_\alpha)<d]
&=\Pr_\alpha[X(\alpha)>0]\nonumber\\
&\leq\frac{\mathbb{E}X(\alpha)}{(q-1)m_{\mathrm{cyc}}}\nonumber\\
&=\frac{V_q(n,d-1)-1}{q^n-1}
  \frac{q^k-1}{(q-1)(n/r)}<1,
\end{align}
where the last inequality is exactly \eqref{eq:constacyclic-bound}. Thus some $\alpha\in K^*$ yields an $[n,k,d]_q$ code.
\end{IEEEproof}

\subsection{Comparison with Gaborit--Z\'emor Double-Circulant Codes}

Theorem~\ref{thm:constacyclic} uses the same orbit-amplified first-moment principle as Gaborit--Z\'emor \cite{GaboritZemor2008}, but its algebraic setting is different:
\begin{itemize}
    \item \textbf{Field versus cyclic ring:} Irreducibility makes $K$ a field, so the random multiplier acts without zero divisors or nontrivial ideals. Consequently, there are no cyclic-ideal parasite terms in the first-moment calculation.
    \item \textbf{Alphabet and rate coverage:} The construction applies to every $q\geq4$ and to the admissible rational rates $k'/r$. As the allowed denominators $r$ grow along the degree families above, these rates form dense subsets of $(0,1)$.
    \item \textbf{Normalized constant:} The exact finite-length condition is \eqref{eq:constacyclic-bound}. For fixed $q$, $r$, and relative distance, it yields projective constant $c=1/r$ in the normalization $\frac{q^k-1}{q-1}<c n\frac{q^n}{V_q(n,d-1)}$. In fact, this normalized inequality with $c=1/r$ is already a sufficient finite-length condition. For every $2\leq d\leq n$, we have $1<V_q(n,d-1)<q^n$, and hence
\[
\frac{q^n}{V_q(n,d-1)}<\frac{q^n-1}{V_q(n,d-1)-1}.
\]
Consequently, the normalized inequality directly implies the exact condition \eqref{eq:constacyclic-bound}, not merely its asymptotic counterpart. In particular, every odd prime power $q\geq5$ admits rate $1/2$ with $c=1/2$. By contrast, the proof of the prime-power-length theorem of Gaborit--Z\'emor admits the explicit sufficient constant $c=0.115$ in this normalization (the paper states $b<0.23$, while its displayed numerical bound also works at $b=0.23$); their separate prime-length estimate gives $c=1/4$ under the additional primitive-root condition. Thus the two constants must be compared together with their respective length hypotheses.
    \item \textbf{Arithmetic restriction:} The admissible block lengths are constrained by the prime divisors of $q-1$. For example, when $q-1$ itself is prime, the smallest possible denominator $r>1$ in this family is $q-1$.
\end{itemize}

\section{The Systematic Linearized-Polynomial and Random-Map Scheme}
\label{sec:linearized}

To achieve a $\Theta(N)$-multiplicative improvement for all prime powers $q$ (including $q=2,3$), all sufficiently large block lengths $N$, and every rate covered by the theorem, we use a systematic graph code $\{(x,L(x))\}$. The general construction includes a saturated regime in which rank-metric duality forces a $t$-wise independent uniform linear ensemble to be the full space of linear maps. We show, however, that the hypotheses of the main theorem force $t<m$ for all sufficiently large $N$; since $t\leq k+1$ by definition, the theorem itself uses only the linearized-polynomial cases.

\subsection{Construction and Exact Independence}

Let $N$ be the block length, $1 \le k < N - 1$ the target dimension, and $m = N - k - 1$ the number of parity-check symbols of an initial $(k+1)$-dimensional systematic code. Fix $d - 1 = \lfloor \delta N \rfloor$ with $0 < \delta < 1 - 1/q$, and let $\gamma = \gamma(q, \delta) > 0$ be the constant from Lemma~\ref{lem:sum-decay}. Set
\begin{equation}
\label{eq:t-choice}
t = \min\left(k + 1,\; \left\lfloor \frac{\gamma}{q - 1} N \right\rfloor\right).
\end{equation}
Put $a_0=k+1$ and $M=\max\{a_0,m\}$, $s_0=\min\{a_0,m\}$. We define a random $\mathbb{F}_q$-linear parity map $L:\mathbb{F}_q^{a_0}\to\mathbb{F}_q^m$ in three cases:
\begin{itemize}
    \item \textbf{Case 1 ($a_0\leq m$):} Here $t\leq a_0=s_0$. Fix an $\mathbb{F}_q$-linear embedding $\iota:\mathbb{F}_q^{a_0}\hookrightarrow\mathbb{F}_{q^m}$, draw $\alpha_0,\ldots,\alpha_{t-1}$ independently and uniformly from $\mathbb{F}_{q^m}$, and set
    \[
    L(x)=\sum_{j=0}^{t-1}\alpha_j\iota(x)^{q^j}\in\mathbb{F}_{q^m}\cong\mathbb{F}_q^m.
    \]
    This uses $tm$ random $q$-ary symbols.
    \item \textbf{Case 2 ($a_0>m$ and $t\leq m$):} Identify $\mathbb{F}_q^{a_0}$ with $\mathbb{F}_{q^{a_0}}$, fix a surjective $\mathbb{F}_q$-linear map $\pi:\mathbb{F}_{q^{a_0}}\to\mathbb{F}_q^m$, draw $\alpha_0,\ldots,\alpha_{t-1}$ independently and uniformly from $\mathbb{F}_{q^{a_0}}$, and set
    \[
    L(x)=\pi\!\left(\sum_{j=0}^{t-1}\alpha_jx^{q^j}\right).
    \]
    This uses $ta_0$ random $q$-ary symbols.
    \item \textbf{Case 3 ($a_0>m$ and $t>m$):} Choose $L$ uniformly from the full vector space $\operatorname{Hom}_{\mathbb{F}_q}(\mathbb{F}_q^{a_0},\mathbb{F}_q^m)$. This uses $a_0m$ random $q$-ary symbols.
\end{itemize}
In all cases the randomness entropy (in bits) is
\begin{equation}
\label{eq:linearized-randomness}
M\min\{t,s_0\}\log_2q.
\end{equation}
The resulting random graph code has dimension $k+1$ deterministically, since its projection onto the first $k+1$ coordinates is the identity:
\begin{equation}
C_L=\{(x,L(x)):x\in\mathbb{F}_q^{k+1}\}\subseteq\mathbb{F}_q^N.
\end{equation}

\begin{lemma}[Exact $t$-Wise Independence]
\label{lem:moore-indep}
For any $1\leq r\leq t$ and any $\mathbb{F}_q$-linearly independent vectors $x_1,\ldots,x_r\in\mathbb{F}_q^{k+1}$, the tuple $(L(x_1),\ldots,L(x_r))$ is uniformly distributed over $(\mathbb{F}_q^m)^r$.
\end{lemma}

\begin{IEEEproof}
In Case 3, this follows immediately from the uniform choice of a linear map: the images of any linearly independent inputs under a uniformly random linear map are independent uniform vectors in $\mathbb{F}_q^m$.

Consider Cases 1 and 2. Let $M=\max\{k+1,m\}$ and view the inputs as elements $y_i$ of $\mathbb{F}_{q^M}$, using $y_i=\iota(x_i)$ in Case 1 and $y_i=x_i$ in Case 2. The $y_i$ are linearly independent over $\mathbb{F}_q$. Define
\[
L_0(y)=\sum_{j=0}^{t-1}\alpha_jy^{q^j}\in\mathbb{F}_{q^M}.
\]
The vector $(L_0(y_1),\ldots,L_0(y_r))^T$ is the image of the uniform coefficient vector $(\alpha_0,\ldots,\alpha_{t-1})^T$ under the $r\times t$ Moore matrix $A=(y_i^{q^j})$. Since $r\leq t\leq M$, the leading $r\times r$ Moore submatrix is nonsingular. Indeed, its determinant factors as
\begin{multline}
\det(y_i^{q^j})_{1\leq i\leq r,\,0\leq j<r}
=y_1\prod_{c_1\in\mathbb{F}_q}(y_2+c_1y_1)\\
\times\prod_{c_1,c_2\in\mathbb{F}_q}
(y_3+c_1y_1+c_2y_2)\ \cdots\\
\times\prod_{c_1,\ldots,c_{r-1}\in\mathbb{F}_q}
\left(y_r+\sum_{\ell=1}^{r-1}c_\ell y_\ell\right),
\end{multline}
which is nonzero by the linear independence of $y_1,\ldots,y_r$. Hence $A$ has full row rank, and $(L_0(y_1),\ldots,L_0(y_r))$ is uniform on $(\mathbb{F}_{q^M})^r$. In Case 1 this is the desired output. In Case 2, applying the surjective linear map $\pi$ coordinatewise preserves joint uniformity on $(\mathbb{F}_q^m)^r$.
\end{IEEEproof}

\begin{remark}[Optimal Randomness Among Uniform Linear Ensembles]
Let $a_0=k+1$, $m=N-k-1$, $M=\max\{a_0,m\}$, and $s_0=\min\{a_0,m\}$. Represent each map $L$ by the transpose of its matrix, $A_L\in\mathbb{F}_q^{a_0\times m}$, so that $L(x)=A_L^{\mathsf T}x$. The ensemble is therefore a uniform choice of $A_L$ from a linear subspace $\mathcal{M}\subseteq\mathbb{F}_q^{a_0\times m}$. Equip this matrix space with the trace inner product
$\langle A,B\rangle=\operatorname{Tr}(AB^{\mathsf T})$, and let $\mathcal{M}^{\perp}$ denote the dual of a linear subspace $\mathcal{M}$. A uniform choice of $A_L$ from $\mathcal{M}$ is $t$-wise independent on linearly independent input tuples if and only if the rank distance of $\mathcal{M}^{\perp}$ is at least $t+1$. Indeed, for independent $x_1,\ldots,x_r$ and arbitrary $y_1,\ldots,y_r\in\mathbb{F}_q^m$, the linear functional
\[
A_L\longmapsto\sum_{i=1}^r y_i^{\mathsf T}A_L^{\mathsf T}x_i
\]
corresponds under this inner product to the matrix $B=\sum_{i=1}^r x_i y_i^{\mathsf T}$. Since $x_1,\ldots,x_r$ are linearly independent, $B$ is nonzero whenever $(y_1,\ldots,y_r)\ne0$. The evaluation map fails to be surjective if and only if there exists a nonzero tuple $(y_1,\ldots,y_r)$ for which this nonzero matrix lies in $\mathcal{M}^{\perp}$. Such a matrix has rank at most $r$. Conversely, any nonzero matrix of rank at most $t$ in $\mathcal{M}^{\perp}$ factors through at most $t$ independent input vectors and witnesses a failure of surjectivity. This proves the stated equivalence.

If $t\leq s_0$, the rank-metric Singleton bound gives
\[
\dim_{\mathbb{F}_q}(\mathcal{M}^{\perp})\leq M(s_0-t),\qquad
\dim_{\mathbb{F}_q}(\mathcal{M})\geq Mt.
\]
If $t>s_0$, no nonzero $a_0\times m$ matrix has rank at least $t+1$, so $\mathcal{M}^{\perp}=\{0\}$ and $\mathcal{M}$ must be the full matrix space, of dimension $a_0m=Ms_0$. Thus every such ensemble requires at least
\[
M\min\{t,s_0\}\log_2q
\]
bits of entropy. The construction above attains this bound: the linearized-polynomial cases use $Mt\log_2q$ bits when $t\leq s_0$, while Case~3 uses the full $a_0m\log_2q$ bits when $t>s_0$ \cite{Delsarte1978}. Equivalently, these are $Mt$ and $a_0m$ $q$-ary symbols, respectively.
\end{remark}

\subsection{Main Theorem and Complete Proof}

\begin{theorem}[\texorpdfstring{$\Theta(N)$}{Theta(N)}-Improvement via Systematic $t$-Wise Independent Linear Maps]
\label{thm:linearized}
Let $q$ be a prime power, $0 < \delta < 1 - 1/q$ be a constant, and $d - 1 = \lfloor \delta N \rfloor$. Let $\gamma = \gamma(q, \delta) > 0$ be the constant from Lemma~\ref{lem:sum-decay}. For all sufficiently large $N$ and any $1 \le k < N - 1$ satisfying
\begin{equation}
\label{eq:linearized-bound}
\frac{q^k - 1}{q - 1} < \frac{\gamma}{4 q (q - 1)} N \cdot \frac{q^N}{V_q(N, d-1)},
\end{equation}
there exists a systematic $[N, k, d]_q$ linear code.
\end{theorem}

\begin{IEEEproof}
Let $B=B_q(N,d-1)$ and set $\rho=|B|/q^N=V_q(N,d-1)/q^N$. Since $t=\min\{k+1,\lfloor\gamma N/(q-1)\rfloor\}$, for all sufficiently large $N$ we have $2\leq t\leq k+1\leq N-1$, so Lemma~\ref{lem:sum-decay} applies to every $2\leq r\leq t$.

Define the set of low-weight projective message points
\[
S(L)=\{[x]\in\mathbb{P}^k(\mathbb{F}_q):(x,L(x))\in B\}.
\]
By \eqref{eq:linearized-bound} and $\rho\leq1$, for all sufficiently large $N$,
\begin{align}
q^{k+1}\rho
&=q(q-1)\frac{q^k-1}{q-1}\rho+q\rho\nonumber\\
&<\frac{\gamma}{4}N+q\rho
<\frac{\gamma}{2}N,
\label{eq:qka-bound}
\end{align}
where the last inequality follows because $\rho$ decays exponentially in $N$ for fixed $0<\delta<1-1/q$.

\textbf{Inactivity of Case~3:}
Let $U_1,U_2$ be independent and uniform on $B$. Since $0\in B$ and $B=-B$, the event $U_2=-U_1$ is contained in $\{U_1+U_2\in B\}$ and has probability $1/|B|$. Applying Lemma~\ref{lem:sum-decay} with $r=2$ gives
\[
\frac{1}{|B|}=\Pr[U_2=-U_1]\leq\Pr[U_1+U_2\in B]\leq e^{-\gamma N},
\]
so $\frac{\gamma N}{\ln q}\leq\log_q|B|$. As $\frac{\ln q}{q-1}\leq\ln2$ for every prime power $q\geq2$, the definition of $t$ yields
\[
t\leq\frac{\gamma N}{q-1}\leq(\ln2)\log_q|B|.
\]
On the other hand, \eqref{eq:qka-bound} and $N=k+1+m$ imply
\[
q^m=\frac{|B|}{q^{k+1}\rho}>\frac{2|B|}{\gamma N},\qquad
m>\log_q|B|-\log_q\!\left(\frac{\gamma N}{2}\right).
\]
Since $\log_q|B|=H_q(\delta)N+o(N)$ and $H_q(\delta)>0$, we have
\[
m-t>(1-\ln2)\log_q|B|-\log_q\!\left(\frac{\gamma N}{2}\right)>0
\]
for all sufficiently large $N$, and therefore $t<m$. By definition $t\leq k+1$, hence $t\leq s_0=\min\{k+1,m\}$. Thus Case~3 is included only to complete the construction for general parameter triples; it is never needed in Theorem~\ref{thm:linearized}.

\textbf{Step 1 (Full-space pooling for circuits of size at most $t+1$):}
For each integer $2\leq r\leq t$, let $R_r(L)$ be the number of ordered linearly independent $r$-tuples $(x_1,\ldots,x_r)\in(\mathbb{F}_q^{k+1})^r$ for which $(x_i,L(x_i))\in B$ for every $i$ and $\sum_{i=1}^r(x_i,L(x_i))\in B$. Let $E_r$ be the event that $S(L)$ contains a minimally projectively dependent subset of size $r+1$.

If $\{[v_1],\ldots,[v_{r+1}]\}\subseteq S(L)$ is minimally projectively dependent, its dependence space is one-dimensional and all coefficients in a nonzero dependence are nonzero. After choosing representatives, there are exactly $q-1$ scalar multiples of a relation-normalized tuple $(w_1,\ldots,w_{r+1})$ satisfying $[w_i]=[v_i]$ and $\sum_iw_i=0$. Each of the $(r+1)!$ permutations of such a tuple gives a distinct ordered linearly independent $r$-tuple counted by $R_r(L)$, because the sum of its first $r$ terms is the negative of the remaining term and $B=-B$. Consequently,
\begin{equation}
\Pr_L[E_r]\leq\frac{\mathbb{E}_L[R_r(L)]}{(q-1)(r+1)!}.
\end{equation}

For every linearly independent $(x_1,\ldots,x_r)$, Lemma~\ref{lem:moore-indep} makes $(L(x_1),\ldots,L(x_r))$ uniform on $(\mathbb{F}_q^m)^r$. Let $U_1,\ldots,U_r$ be independent and uniform on $B$. Writing $u_i=(x_i,z_i)\in\mathbb{F}_q^N$ and dropping the independence restriction on the $x_i$ gives
\begin{align}
\mathbb{E}_L[R_r(L)]
&=q^{-rm}\sum_{\substack{x_1,\ldots,x_r\\\text{indep.}}}
\sum_{z_1,\ldots,z_r}
\prod_{i=1}^r\mathbf{1}_B(x_i,z_i)\nonumber\\
&\qquad\cdot\mathbf{1}_B\!\left(\sum_{i=1}^r(x_i,z_i)\right)\nonumber\\
&\leq q^{-rm}\sum_{u_1,\ldots,u_r}
\prod_{i=1}^r\mathbf{1}_B(u_i)\nonumber\\
&\qquad\cdot\mathbf{1}_B\!\left(\sum_{i=1}^ru_i\right)\nonumber\\
&=\left(\frac{|B|}{q^m}\right)^r
\Pr\left[U_1+\cdots+U_r\in B\right].
\end{align}
Since $N=k+1+m$, we have $|B|/q^m=q^{k+1}\rho$. Lemma~\ref{lem:sum-decay} therefore yields
\[
\mathbb{E}_L[R_r(L)]\leq(q^{k+1}\rho)^r e^{-\gamma N}.
\]
Summing over $2\leq r\leq t$ and using \eqref{eq:qka-bound},
\begin{align}
\Pr_L\left[\bigcup_{r=2}^tE_r\right]
&\leq\frac{e^{-\gamma N}}{q-1}
\sum_{r=2}^t\frac{(q^{k+1}\rho)^r}{(r+1)!}\nonumber\\
&\leq\frac{e^{-\gamma N+q^{k+1}\rho}}{q-1}
\leq\frac{1}{q-1}e^{-\gamma N/2}.
\label{eq:circuit-union}
\end{align}

\textbf{Step 2 (Markov truncation and systematic elimination):}
If $t=k+1$, every minimally projectively dependent subset of $\mathbb{P}^k(\mathbb{F}_q)$ has size at most $k+2=t+1$. Thus \eqref{eq:circuit-union} implies that $S(L)$ is projectively independent with positive probability.

If $t=\lfloor\gamma N/(q-1)\rfloor<k+1$, we also control $|S(L)|$. By one-wise uniformity of $L$,
\begin{align}
\mathbb{E}_L[|S(L)|]
&=\frac{1}{q-1}\sum_{x\in\mathbb{F}_q^{k+1}\setminus\{0\}}
\frac{V_q(m,d-1-\mathrm{wt}(x))}{q^m}\nonumber\\
&<\frac{|B|}{q^m(q-1)}
=\frac{q^{k+1}\rho}{q-1}
<\frac{\gamma N}{2(q-1)}
<\frac{t+2}{2},
\end{align}
where $V_q(m,s)$ is understood to be zero for $s<0$. Markov's inequality gives $\Pr_L[|S(L)|\geq t+2]<1/2$. Together with \eqref{eq:circuit-union}, this shows that, for all sufficiently large $N$, there is a positive probability that $|S(L)|\leq t+1$ and none of the events $E_2,\ldots,E_t$ occurs. Any projectively dependent set of at most $t+1$ points contains a minimally dependent subset of one of these sizes, so $S(L)$ is projectively independent.

Fix such an $L$. By Lemma~\ref{lem:hyperplane}, there is a $k$-dimensional subspace $V'=\ker(\varphi)\subseteq\mathbb{F}_q^{k+1}$, for some nonzero $\mathbb{F}_q$-linear functional $\varphi:\mathbb{F}_q^{k+1}\to\mathbb{F}_q$, with $\mathbb{P}(V')\cap S(L)=\emptyset$. The subcode
\[
C'=\{(x,L(x)):x\in V'\}
\]
has dimension $k$ and minimum distance at least $d$. Choose a coordinate $i$ with $\varphi(e_i)\ne0$. The equation $\varphi(x)=0$ expresses $x_i$ as a linear combination of the other $k$ message coordinates, so after reordering coordinates, $C'$ is a systematic $[N,k,d]_q$ code.
\end{IEEEproof}

\subsection{Comparison with Yuan--Zhu's Random Generator Matrix}

Compared with Yuan--Zhu's uniformly random matrix $G\in\mathbb{F}_q^{(k+1)\times N}$ \cite{YuanZhu2026b}, the systematic linear-map construction has the following features:
\begin{enumerate}
    \item \textbf{Reduced randomness:} The full-matrix ensemble uses $(k+1)N$ independent uniform $q$-ary symbols. Set $M=\max\{k+1,m\}$ and $s_0=\min\{k+1,m\}$. In the general three-case ensemble, the systematic map uses $M\min\{t,s_0\}$ such symbols. Under Theorem~\ref{thm:linearized}, the saturation case is inactive and $t\leq s_0$, so the theorem uses $Mt$ $q$-ary symbols, or $Mt\log_2q$ bits. For every fixed rate strictly between $0$ and $1$, this is still $\Theta(N^2)$ symbols, but is strictly smaller than $(k+1)N$; the reduction factor depends on $q$, $\delta$, and the rate.
    \item \textbf{Systematic form and refined circuit counting:} The final code is systematic by construction and full rank because its first $k+1$ coordinates determine the message. For a minimally dependent set of size $r+1$, the ordered normalized relation contributes $(q-1)(r+1)!$ tuples to $R_r(L)$. This yields the denominator $(r+1)!$ in \eqref{eq:circuit-union}, an additional factor of order $r+1$ compared with counting an independent $r$-set and then choosing its dependent point. The displayed constant $\gamma/[4q(q-1)]$ reflects a conservative slack allocation in \eqref{eq:qka-bound}: the theorem hypothesis bounds the first contribution $q(q-1)\frac{q^k-1}{q-1}\rho$ by $\gamma N/4$, and exponential decay of $\rho$ makes the remaining contribution $q\rho$ at most $\gamma N/4$. Thus $q^{k+1}\rho<\gamma N/2$, which leaves an exponential margin in the circuit estimate and makes the Markov failure probability smaller than $1/2$. The denominator $4$ is due to this fixed slack choice (together with the fixed Markov cutoff), not to replacing the factorial sum by an exponential; sharpening the factorial sum alone changes prefactors but does not improve the exponential threshold in this proof.
\end{enumerate}

\section{Conclusion and Future Directions}
\label{sec:conclusion}

As summarized in Table~\ref{tab:comparison}, the four constructions exhibit two complementary mechanisms. Symmetry-induced clustering (Gaborit--Z\'emor and the constacyclic $\alpha x$ scheme) uses linear randomness entropy, but is restricted by the available algebraic symmetries and block lengths. In the constacyclic family, the normalized constant is $1/r$, including $1/2$ at rate $1/2$ for odd prime powers $q\geq5$; the Gaborit--Z\'emor infinite prime-power family admits the explicit sufficient constant $0.115$ in the normalization used here, while its separate prime-length case reaches $1/4$ under a primitive-root condition. High-order decorrelation followed by hyperplane elimination (Yuan--Zhu and the systematic linear-map construction) applies to all prime powers and all rates covered by the theorem, at the cost of quadratic randomness entropy.

We highlight two promising directions for future research:
\begin{enumerate}
    \item \textbf{Breaking the $\Theta(N^2)$ Randomness Barrier for $q=2$ and Arbitrary Rates:} For every fixed rate strictly between $0$ and $1$, the message and parity dimensions are both $\Theta(N)$, and $t=\Theta(N)$; the rank-metric lower bound therefore forces $\Omega(N^2)$ random bits for any uniform linear ensemble with this degree of $t$-wise independence. Achieving a $\Theta(N)$-multiplicative improvement with only $O(N)$ random bits for binary linear codes across arbitrary rates must consequently exploit additional structure beyond generic linear $t$-wise independence.
    \item \textbf{Surpassing $\Theta(N)$ over Small Alphabets:} Both local sparsity in Hamming graphs \cite{JiangVardy2004, VuWu2005} and minimal-circuit union bounds \cite{YuanZhu2026b} hit a logarithmic wall at $\Theta(N)$. Obtaining an $\omega(N)$-multiplicative improvement for binary codes---linear or nonlinear---remains one of the central open problems in coding theory.
\end{enumerate}


\begin{thebibliography}{99}

\bibitem{Gilbert1952}
E.~N.~Gilbert, ``A comparison of signalling alphabets,'' \emph{Bell Syst.\ Tech.\ J.}, vol.~31, no.~3, pp.~504--522, 1952.

\bibitem{Varshamov1957}
R.~R.~Varshamov, ``Estimate of the number of signals in error correcting codes,'' \emph{Dokl.\ Akad.\ Nauk SSSR}, vol.~117, pp.~739--741, 1957.

\bibitem{TVZ1982}
M.~A.~Tsfasman, S.~G.~Vl\u{a}du\c{t}, and T.~Zink, ``Modular curves, Shimura curves, and Goppa codes, better than Varshamov--Gilbert bound,'' \emph{Math.\ Nachr.}, vol.~109, no.~1, pp.~21--28, 1982.

\bibitem{JiangVardy2004}
T.~Jiang and A.~Vardy, ``Asymptotic improvement of the Gilbert--Varshamov bound on the size of binary codes,'' \emph{IEEE Trans.\ Inf.\ Theory}, vol.~50, no.~8, pp.~1655--1664, Aug.\ 2004.

\bibitem{VuWu2005}
V.~Vu and L.~Wu, ``Improving the Gilbert--Varshamov bound for $q$-ary codes,'' \emph{IEEE Trans.\ Inf.\ Theory}, vol.~51, no.~9, pp.~3200--3208, Sep.\ 2005.

\bibitem{GaboritZemor2008}
P.~Gaborit and G.~Z\'emor, ``Asymptotic improvement of the Gilbert--Varshamov bound for linear codes,'' \emph{IEEE Trans.\ Inf.\ Theory}, vol.~54, no.~9, pp.~3865--3872, Sep.\ 2008.

\bibitem{Kasami1974}
T.~Kasami, ``A Gilbert--Varshamov bound for quasi-cyclic codes of rate $1/2$,'' \emph{IEEE Trans.\ Inf.\ Theory}, vol.~20, no.~5, p.~679, Sep.\ 1974.

\bibitem{Hao2022}
J.~Hao, H.~Huang, G.~V.~Livshyts, and K.~Tikhomirov, ``Distribution of the minimum distance of random linear codes,'' \emph{IEEE Trans.\ Inf.\ Theory}, vol.~68, no.~10, pp.~6388--6401, Oct.\ 2022.

\bibitem{YuanZhu2026a}
C.~Yuan and R.~Zhu, ``Improvement of the Gilbert--Varshamov bound for linear codes and quantum codes,'' \emph{arXiv preprint arXiv:2601.18590v2}, 2026.

\bibitem{YuanZhu2026b}
C.~Yuan and R.~Zhu, ``A $\Theta(n)$-multiplicative improvement of the Gilbert--Varshamov bound for linear and quantum codes,'' \emph{arXiv preprint arXiv:2611.16447v1}, Nov.\ 2026.

\bibitem{Saglam2026}
M.~Sa\u{g}lam, ``Linear codes exceeding the Gilbert--Varshamov bound,'' \emph{arXiv preprint arXiv:2612.08065}, 2026.

\bibitem{Delsarte1978}
P.~Delsarte, ``Bilinear forms over a finite field, with applications to coding theory,'' \emph{J. Combin. Theory Ser. A}, vol.~25, no.~3, pp.~226--241, 1978.

\bibitem{LidlNiederreiter}
R.~Lidl and H.~Niederreiter, \emph{Finite Fields}, 2nd ed.\ Cambridge, U.K.: Cambridge Univ.\ Press, 1997.

\end{thebibliography}
\end{document}